\documentclass[
    aps,
    pra,
    reprint,
    superscriptaddress,
    nofootinbib
]{revtex4-2}

\usepackage{amsmath}
\usepackage{amssymb}
\usepackage{graphicx}
\usepackage{hyperref}
\usepackage{xcolor}

\newcommand{\ket}[1]{\left|#1\right\rangle}
\newcommand{\bra}[1]{\left\langle#1\right|}
\newcommand{\braket}[2]{\left\langle#1\middle|#2\right\rangle}
\newcommand{\mel}[3]{\left\langle#1\middle|#2\middle|#3\right\rangle}

\hypersetup{
  colorlinks=true,
  citecolor=blue,
  urlcolor=magenta,
  linkcolor=black
}

\begin{document}

\title{Perfect Quantum State Transfer from a
Krylov-Space Perspective}

\author{Parsa Kafashi}
\email{parsa.kafashi@physics.sharif.edu}
\affiliation{Department of Physics, Sharif University of Technology,
P.O. Box 11155-9161, Tehran, Iran}

\author{Niloofar Vardian}
\email{vardian@sharif.edu}
\affiliation{Department of Physics, Sharif University of Technology,
P.O. Box 11155-9161, Tehran, Iran}
\affiliation{Research Center for High Energy Physics,
Department of Physics, Sharif University of Technology,
P.O. Box 11155-9161, Tehran, Iran}

\begin{abstract}
We formulate quantum state transfer as a localization
problem in Krylov space and use this perspective to
engineer transfer Hamiltonians from auxiliary generators
with saturating complexity. A reference state or operator
selects a dynamically accessible subspace. When the
generator on this subspace has a chain representation
aligned with the relevant physical states or operators,
the auxiliary Lanczos coefficients can be matched to
physical couplings and onsite terms. For an
endpoint-seeded, excitation-preserving XY chain, the
state Krylov basis coincides with the single-excitation
site basis, making perfect endpoint transfer equivalent
to maximal spread complexity. A fictitious-spin
generator then recovers the established square-root
coupling profile. Extending the construction to driven
spins yields time-dependent couplings and fields,
including exact resonant pulse protocols, while more
general driving is assessed numerically through a
piecewise Magnus expansion. In operator space, a
closed Majorana Krylov chain similarly recovers the
engineered Ising interactions and transverse fields
for measurement-assisted transfer through an
uninitialized medium. The full operator evolution
supplies the endpoint identities required for decoding,
clarifying the distinction between operator localization
and qubit transfer. Together, these constructions
provide a common framework for coupling design and
transfer certification in state and operator Krylov
spaces.
\end{abstract}

\maketitle

\section{Introduction}

An excitation can propagate far from its initial position
without arriving reliably at a prescribed receiver. This
distinction separates the spreading of a quantum state
from the task of quantum state transfer. Propagation
concerns where the state goes, whereas transfer requires
its coherent reconstruction at a particular destination.
Understanding when a measure of spreading can certify
successful transfer is therefore important when relating
dynamical complexity to quantum-information transport
\cite{parker2019universal,balasubramanian2022quantum,nandy2025quantum}.

Spin chains provide a natural setting in which to examine
this question. Their interactions can carry quantum
information between spatially separated registers without
requiring a sequence of individually controlled swap
operations \cite{bose2007quantum,kay2010perfect}. Bose demonstrated
that an unmodulated spin chain can serve as a quantum
communication channel \cite{bose2003quantum,wojcik2005unmodulated}.
Subsequently, Christandl and collaborators showed that
suitably engineered interactions permit perfect state
transfer over chains of arbitrary length
\cite{christandl2004perfect,christandl2005perfect}.
Perfect transfer has since been demonstrated experimentally
in contexts such as photonic lattices and superconducting
circuits \cite{perezleija2013coherent,chapman2016experimental,li2018perfect}.
State transfer is relevant well beyond spin chains:
it underlies quantum-network protocols and the quantum
internet \cite{cirac1997quantum,kimble2008quantum}, interconnects in
scalable ion-trap and solid-state quantum processors
\cite{bose2007quantum}, robust transport in disordered or
unpolarized spin systems \cite{yao2011robust}, and excitation
transport in photonic lattices and light-harvesting
complexes \cite{perezleija2013coherent,mohseni2008environment}.

Perfect state transfer is, however, a restrictive
dynamical property. In the single-excitation sector,
it requires the phases of all eigenmodes participating
in the evolution to recombine at the receiver at a
common time. For positive nearest-neighbor chains,
endpoint transfer requires mirror symmetry and
appropriate spectral phase matching
\cite{vinet2012how,kay2010perfect,
albanese2004mirror,karbach2005spin,
kostak2007perfect}.
Generic coupling profiles do not satisfy these
conditions. Even when exact transfer is impossible,
the receiver probability may approach unity arbitrarily
closely, giving rise to pretty good state transfer
\cite{godsil2017state,
vinet2012almost,godsil2012number}.
Transfer in the presence of disorder, imperfections,
and extended couplings has been studied in
\cite{zwick2011robustness,petrosyan2010state,
dechiara2005from,kay2006perfect}.

A complementary description of quantum evolution is
provided by Krylov complexity. Starting from a reference
operator, successive commutators with the Hamiltonian
generate a dynamically accessible operator subspace.
The Lanczos algorithm constructs an orthonormal basis
in which the commutator superoperator is tridiagonal,
representing Heisenberg evolution as propagation on
an effective operator Krylov chain
\cite{parker2019universal}.
Its state counterpart, known as spread complexity,
uses successive applications of the Hamiltonian to a
reference state and describes Schr\"odinger evolution
on a state Krylov chain
\cite{balasubramanian2022quantum,caputa2022geometry}.
These constructions of complexity have been related
to a variety of subjects, including quantum chaos
\cite{camargo2026toward,chen2025dissecting, astaneh2025average},
many-body localization and quantum phase transitions
\cite{pain2026krylov,peacock2026anderson,liu2025two,
grabarits2026universal},
cosmology \cite{li2026krylov,motaharfar2026quantum},
open quantum systems
\cite{bhattacharyya2026krylov,
baggioli2026quantum},
and holography
\cite{heller2025krylov,ambrosini2025operator,fatemiabhari2026krylov, vardian2024krylov, vardian2026modular}.

The central observation in this work is that, when
the state Krylov basis coincides with the physical
site basis, perfect endpoint transfer is equivalent
to saturation of spread complexity. This identification
also provides an engineering prescription: the Lanczos
coefficients of an auxiliary generator with terminal
localization can be translated into physical transfer
controls.

We first consider an excitation-preserving XY chain
whose spins, apart from the sender, are initially
unexcited. The input qubit is encoded as
\begin{equation}
|\Psi(0)\rangle
=
\alpha|\mathrm{vac}\rangle+\beta|1\rangle,
\qquad
|1\rangle=\sigma_1^+|\mathrm{vac}\rangle.
\end{equation}
Since $H|\mathrm{vac}\rangle=0$ and
$[H,\hat N]=0$, the vacuum is stationary, while
the excitation remains within the $N$-dimensional
single-excitation sector:
\begin{equation}
|\Psi(t)\rangle
=
\alpha|\mathrm{vac}\rangle
+
\beta e^{-iHt}|1\rangle.
\end{equation}
Transfer of the encoded qubit therefore reduces to
transfer of the excitation $|1\rangle$, followed by
a known local phase correction
(Sec.~\ref{sec:pst}).
It is this single-excitation dynamics that we analyze
with the Krylov construction, using as reference state
$|\psi_0\rangle=|1\rangle$, so that
$|K_0\rangle=|\psi_0\rangle$.

In this sector the Hamiltonian is tridiagonal in the
site basis, because the excitation hops only between
nearest neighbors. For positive hopping amplitudes,
the Lanczos recursion started from $|1\rangle$
reproduces the ordered site basis:
$|K_n\rangle=|n+1\rangle$.
The off-diagonal Lanczos coefficients are then the
physical hopping amplitudes. The Krylov chain
\emph{is} the physical chain.
The spread complexity is consequently the mean
displacement of the excitation from the sender,
\begin{equation}
C(t)
=
\sum_{j=1}^{N}(j-1)P_j(t),
\end{equation}
with $P_j(t)$ the excitation probability at site $j$.
Because $N-1$ is the largest Krylov index,
\begin{equation}
C(T)=N-1
\quad\Longleftrightarrow\quad
P_N(T)=1.
\end{equation}
Thus PST is equivalent to complete localization
at the last Krylov vector.

For these site-aligned state Krylov chains, the
Lanczos coefficients of an auxiliary generator
whose complexity saturates supply hopping amplitudes
that realize endpoint transfer. Conversely, if the
excitation-sector complexity never saturates, exact
endpoint transfer does not occur. Engineering the
couplings thus amounts to finding the Lanczos
coefficients of a Krylov chain whose complexity
saturates. The fictitious-spin generator provides
an analytically solvable example and reproduces
the established square-root coupling profile.
We also extend the construction to a driven spin,
obtaining time-dependent interactions and onsite
fields.

We further extend the construction to operator space
for measurement-assisted transfer through an
uninitialized medium
\cite{difranco2008perfect}.
An endpoint operator evolves within a closed
Majorana Krylov chain, whose Lanczos coefficients
determine the Ising interactions and transverse
fields. The full operator evolution then supplies
the endpoint identities needed for the measurement
and correction protocol. In this setting,
operator-complexity saturation supplies the
localization condition, while the endpoint identities
establish its connection to qubit transfer.

The paper is organized as follows.
Section~\ref{sec:pst} reviews state transfer in spin
chains, its spectral conditions, and the engineered
chain as a fictitious spin.
Section~\ref{sec:krylov} introduces the operator and
state Krylov constructions, establishes the coincidence
of the state Krylov and site bases for endpoint-seeded
nearest-neighbor chains, and derives the equivalence
between spread-complexity saturation and perfect
endpoint transfer.
Section~\ref{sec:engineering_section} derives the
engineered couplings, including the standard
$J_j\propto\sqrt{j(N-j)}$ profile
\cite{christandl2004perfect}, from the Lanczos
coefficients and extends the construction to a
time-dependent driven spin.
The driven-spin Lanczos coefficients are obtained
in closed form \cite{takahashi2025krylov};
resonant pulse protocols give exact transfer,
while a piecewise Magnus expansion provides a
numerical test for more general driving
\cite{farajiastaneh2026krylov}.
Section~\ref{sec:operator_pst} extends the construction
to operator space, recovering the controls and
decoding relations for transfer through an
uninitialized medium.

We conclude with a discussion of the scope and
limitations of the framework and possible directions
for future work.

\section{Quantum state transfer in spin chains}
\label{sec:pst}

\subsection{The single-excitation sector}

Consider an open chain of $N$ two-level systems with Hamiltonian
\begin{equation}
H=
\frac{1}{2}
\sum_{j=1}^{N-1}
J_j
\left(
\sigma_j^x\sigma_{j+1}^x
+
\sigma_j^y\sigma_{j+1}^y
\right),
\label{eq:spin_hamiltonian}
\end{equation}
where $J_j>0$. Let $\ket{0}$ be the unexcited
local state with $\sigma^+\ket{0}=\ket{1}$, and
$\ket{\mathrm{vac}}=\ket{0}^{\otimes N}$. The total excitation
number
\begin{equation}
\hat N=\sum_{j=1}^{N}\sigma_j^+\sigma_j^-
\end{equation}
commutes with $H$, so the Hilbert space splits into invariant
sectors of fixed excitation number. An initial state with a
single excitation,
\begin{equation}
\ket{j}=\sigma_j^+\ket{\mathrm{vac}},\qquad j=1,\ldots,N,
\end{equation}
evolves entirely inside the $N$-dimensional sector
$\mathcal H_1=\mathrm{span}\{\ket{j}\}$. The restriction of
Eq.~\eqref{eq:spin_hamiltonian} to this sector is the hopping
Hamiltonian
\begin{equation}
H_1=
\sum_{j=1}^{N-1}
J_j
\left(
\ket{j+1}\bra{j}
+
\ket{j}\bra{j+1}
\right).
\label{eq:single_excitation_hamiltonian}
\end{equation}
This is an exact restriction of the many-spin dynamics.

We initialize the excitation at the first site,
$\ket{\psi(0)}=\ket{1}$. Then
\begin{align}
\ket{\psi(t)}
&=
e^{-iH_1t}\ket{1}
=
\sum_{j=1}^{N}f_{j1}(t)\ket{j},\nonumber\\
f_{j1}(t)&=\mel{j}{e^{-iH_1t}}{1},
\label{eq:excitation_evolution}
\end{align}
and the receiver probability is $P_N(t)=|f_{N1}(t)|^2$.
Perfect endpoint transfer occurs at time $T$ if $P_N(T)=1$,
equivalently
\begin{equation}
e^{-iH_1T}\ket{1}=e^{i\theta}\ket{N}
\label{eq:pst_state}
\end{equation}
for some real phase $\theta$.

To transfer an arbitrary qubit,  the chain starts in
\begin{equation}
   \ket{\Psi(0)}= \alpha\ket{\mathrm{vac}}+\beta\ket{1}
\end{equation}  
The vacuum is
stationary, so the state evolves to\\
\begin{equation}\label{eq:time evolved state}
    \ket{\Psi(t)}=\alpha\ket{\mathrm{vac}}+\beta\sum_jf_{j1}(t)\ket{j}.
\end{equation}
When Eq.~\eqref{eq:pst_state} holds, the relative phase
$e^{i\theta}$ is removed by a known local phase operation, so
perfect excitation transfer implements transfer of an arbitrary
qubit \cite{christandl2004perfect}.

\subsection{Spectral conditions for PST}

Let $H_1\ket{E_k}=E_k\ket{E_k}$ with
$E_0<E_1<\cdots<E_{N-1}$. For positive couplings the Jacobi
matrix $H_1$ has a simple spectrum and every eigenvector
overlaps with the endpoint $\ket{1}$. The transfer amplitude is
\begin{equation}
f_{n1}(t)
=
\sum_{k=0}^{N-1}
e^{-iE_kt}\braket{n}{E_k}\braket{E_k}{1}.
\label{eq:spectral_amplitudes}
\end{equation}
Perfect transfer implies
$\mel{1}{H_1^m}{1}=\mel{N}{H_1^m}{N}$ for every
$m\geq0$. The endpoint spectral measures therefore coincide,
which for a Jacobi matrix with positive off-diagonal entries
forces mirror symmetry \cite{kay2006perfect,kay2010perfect},
\begin{equation}
J_j=J_{N-j}.
\label{eq:mirror_symmetry}
\end{equation}
Mirror symmetry is not sufficient: the eigenvalue phases must
match the alternating reflection parities,
\begin{equation}
e^{-iE_kT}
=
e^{i\theta}(-1)^{N-1-k},
\qquad k=0,\ldots,N-1,
\label{eq:spectral_phase_condition}
\end{equation}
equivalently $(E_{k+1}-E_k)T=(2m_k+1)\pi$ with $m_k$ a
nonnegative integer. For a
mirror-symmetric chain this phase condition is necessary and
sufficient.
As an example, the uniform chain $J_j=J$ has the
ascending spectrum
\begin{equation}
E_k=-2J\cos\!\left[\frac{(k+1)\pi}{N+1}\right],
\qquad k=0,\ldots,N-1.
\end{equation}
It is mirror symmetric, but its spectrum satisfies
the phase condition only for $N=2,3$, with first
transfer times $\pi/(2J)$ and $\pi/(\sqrt{2}J)$,
respectively.
For certain longer uniform chains, the receiver
probability approaches unity arbitrarily closely
without attaining it at any finite time, giving
pretty good state transfer
\cite{vinet2012almost,godsil2012number}.

\subsection{The engineered chain as a single spin}
\label{sec:single_spin_reduction}

The standard perfect-transfer couplings are
\begin{equation}
J_j=J_0\sqrt{j(N-j)}.
\label{eq:engineered_couplings}
\end{equation}
Their structure is explained by the fact that, in the
single-excitation sector, the chain is a single fictitious spin
\cite{christandl2004perfect}.
Introduce the irreducible spin-$S$ representation of dimension
$N$,
\begin{equation}
2S+1=N,\qquad S=\frac{N-1}{2},
\end{equation}
with $S_z$ eigenstates $\ket{S,m}$, and identify
\begin{equation}
W\ket{j}=\ket{S,m_j},\qquad m_j=S-j+1,
\label{eq:site_spin_identification}
\end{equation}
where $W:\mathcal H_1\to\mathcal H_S$ is unitary. With this ordering the
sender is the highest-weight state, as in the Krylov construction of
Sec.~\ref{sec:time_dependent}. From
$S_\pm\ket{S,m}=\sqrt{(S\mp m)(S\pm m+1)}\ket{S,m\pm1}$ and
$S_x=(S_++S_-)/2$,
\begin{equation}
\mel{S,m_{j+1}}{S_x}{S,m_j}
=
\tfrac12\sqrt{j(N-j)}.
\label{eq:Sx_matrix_element}
\end{equation}
Hence, for the profile in Eq.~\eqref{eq:engineered_couplings},
\begin{equation}
WH_1W^\dagger=2J_0S_x.
\label{eq:single_spin_equivalence}
\end{equation}
The sender and receiver are the extremal states
$W\ket{1}=\ket{S,S}$ and $W\ket{N}=\ket{S,-S}$, and the
propagator is a rotation by angle $2J_0t$ about the $x$ axis
.
This gives
\begin{equation}
f_{N1}(t)=\left[-i\sin(J_0t)\right]^{N-1},
\qquad
P_N(t)=\sin^{2(N-1)}(J_0t),
\label{eq:engineered_probability}
\end{equation}
and perfect transfer at
\begin{equation}
T_{\mathrm{PST}}=\frac{\pi}{2J_0},
\qquad
e^{-iH_1T_{\mathrm{PST}}}\ket{1}=(-i)^{N-1}\ket{N},
\label{eq:engineered_time}
\end{equation}
the rotation by $\pi$ exchanging the poles. Comparisons between
chains of different sizes at fixed maximum physical coupling
require rescaling $J_0$ with $N$.
Note the tridiagonal form of $WH_1W^\dagger=2J_0S_x$. It brings to
mind a possible connection between engineering the couplings of an XY chain
and the Lanczos algorithm, whose output is precisely a tridiagonal matrix.
To make this connection precise, in the next section we introduce the Krylov
construction and the spread complexity.

\section{Krylov representation and transfer criteria }
\label{sec:krylov}

Krylov complexity was introduced to characterize operator
growth through Heisenberg evolution
\cite{parker2019universal}.
Both operator and state evolution admit a Krylov-chain
description. We denote their basis vectors by $|K_n)$
and $\ket{K_n}$, respectively, and use $X_K$ for the
Krylov position operator in either space. The bracket
notation distinguishes the two settings.

For a time-independent Hermitian Hamiltonian $H$, equip
operator space with the normalized Hilbert--Schmidt
inner product
\begin{equation}
(A|B)=\frac{1}{d}\operatorname{Tr}(A^\dagger B),
\end{equation}
where $d=\dim\mathcal H$, and define the Hermitian
commutator superoperator $\mathcal L A=[H,A]$.
Starting from a normalized reference operator $O_0$,
successive commutators generate the operator Krylov space
\begin{equation}
\mathcal K_{\mathrm{op}}
=
\operatorname{span}\{\mathcal L^mO_0\}_{m\geq0},
\end{equation}
which contains the entire Heisenberg orbit
$|O_0(t))=e^{i\mathcal L t}|O_0)$.
Lanczos iteration constructs an orthonormal basis
$\{|K_n)\}_{n=0}^{M-1}$, with $|K_0)=|O_0)$, satisfying
\begin{equation}
\mathcal L|K_n)
=
b_{n+1}^{\mathrm{op}}|K_{n+1})
+a_n^{\mathrm{op}}|K_n)
+b_n^{\mathrm{op}}|K_{n-1}).
\end{equation}
Here $b_0^{\mathrm{op}}=b_M^{\mathrm{op}}=0$, the
diagonal coefficients are real, and phases are chosen
so that the nonzero off-diagonal coefficients are
positive.

Writing
\begin{equation}
|O_0(t))
=
\sum_{n=0}^{M-1}\chi_n(t)|K_n),
\end{equation}
define the Krylov position operator on operator space by
\begin{equation}
X_K=\sum_{n=0}^{M-1}n|K_n)(K_n|.
\end{equation}
The operator Krylov complexity is its expectation value,
\begin{equation}
\begin{aligned}
C_{\mathrm{op}}(t)
&=(O_0(t)|X_K|O_0(t))
\\
&=\sum_{n=0}^{M-1}n|\chi_n(t)|^2.
\end{aligned}
\label{eq:operator_complexity}
\end{equation}
Thus operator complexity measures the mean position
on the operator Krylov chain. The dynamically explored
operator space can be much smaller than the full
$d^2$-dimensional operator space.

The state counterpart of this construction is known as
\emph{spread complexity}
\cite{balasubramanian2022quantum,caputa2022geometry}.
For a normalized reference state $\ket{\psi_0}$, define
\begin{equation}
\mathcal K
=
\operatorname{span}\{H^m\ket{\psi_0}\}_{m\geq0}.
\end{equation}
The Lanczos algorithm
\cite{lanczos1950iteration,viswanath1994recursion}
constructs an orthonormal basis
$\{\ket{K_n}\}_{n=0}^{L}$, with
$\ket{K_0}=\ket{\psi_0}$, obeying
\begin{equation}
H\ket{K_n}
=
b_{n+1}\ket{K_{n+1}}
+a_n\ket{K_n}
+b_n\ket{K_{n-1}}.
\label{eq:lanczos_recursion}
\end{equation}
Here $b_0=b_{L+1}=0$, the $a_n$ are real, and phases
are chosen so that the nonzero $b_n$ are positive.
Writing
\begin{equation}
\ket{\psi(t)}
=
e^{-iHt}\ket{\psi_0}
=
\sum_{n=0}^{L}\varphi_n(t)\ket{K_n},
\end{equation}
the Schr\"odinger equation becomes nearest-neighbor
propagation on the Krylov chain,
\begin{equation}
i\dot{\varphi}_n
=
b_n\varphi_{n-1}
+a_n\varphi_n
+b_{n+1}\varphi_{n+1},
\qquad
\varphi_n(0)=\delta_{n0}.
\label{eq:krylov_amplitude_equation}
\end{equation}
On state space, the Krylov position operator is
\begin{equation}
X_K=\sum_{n=0}^{L}n\ket{K_n}\bra{K_n},
\end{equation}
and its expectation value gives the spread complexity,
\begin{equation}
\begin{aligned}
C(t)
&=\mel{\psi(t)}{X_K}{\psi(t)}
\\
&=\sum_{n=0}^{L}n|\varphi_n(t)|^2.
\end{aligned}
\label{eq:general_complexity}
\end{equation}
Its associated spread variance is
\begin{equation}
\begin{aligned}
V(t)
&=\langle X_K^2\rangle_t-\langle X_K\rangle_t^2
\\
&=\sum_{n=0}^{L}[n-C(t)]^2|\varphi_n(t)|^2,
\end{aligned}
\label{eq:general_spread_variance}
\end{equation}
where $\langle A\rangle_t=\mel{\psi(t)}{A}{\psi(t)}$.
Thus $C$ measures the mean Krylov position, while $V$
measures the spread about that mean. When the state
Krylov basis coincides with the physical site basis,
these quantities become the mean displacement and
position variance of the excitation.

\subsection{Tridiagonal Hamiltonians: the Krylov basis is the physical basis}
\label{sec:krylov_physical}


The generalization of the single-excitation Hamiltonian $H_1$ of Sec.~\ref{sec:pst} acts
tridiagonally in the orthonormal site basis $\{\ket{j}\}_{j=1}^N$:
\begin{equation}
\begin{aligned}
H_1\ket{j}
&= J_j\ket{j+1}+\epsilon_j\ket{j}
   +J_{j-1}\ket{j-1},\\
&\qquad J_j>0,\quad 1\leq j<N.
\end{aligned}
\end{equation}
where terms beyond the endpoints are omitted. With $\ket{1}$ as the
reference state, this relation is already the Lanczos recurrence:
the coefficient of each forward step is positive, as required by
the Lanczos normalization convention. Thus, setting $n=j-1$, we
can read off
\begin{equation}
\ket{K_n}=\ket{n+1}, \qquad
a_n=\epsilon_{n+1}, \qquad
b_n=J_n .
\label{eq:krylov_equals_site}
\end{equation}
Here $0\le n<N$ for the basis vectors and diagonal coefficients,
and $1\le n<N$ for the bond coefficients, with $b_0=0$.
If a bond coupling vanishes, the Krylov chain generated from
$\ket{1}$ terminates at the first such bond.
Since the Krylov basis is the set of single-excitation site states,
$\ket{K_n}=\ket{n+1}$, the Krylov amplitudes are the transfer amplitudes,
$\varphi_n(t)=f_{n+1,1}(t)$.

For the XY chain restricted to the single-excitation sector,
$H_1$ has no onsite terms, $\epsilon_j=0$, so all diagonal Lanczos coefficients
vanish, $a_n=0$, and $b_n=J_n$. With the initial state a single excitation at
site $1$. 

The vacuum plays no role in this construction since the coefficient $\alpha$ does not change in time, as shown in Eq.~\eqref{eq:time evolved state}. What is evolving is the excitation $\ket{1}$, hence, it is reasonable in our construction of the Krylov basis to consider the reference state as $\ket{K_0}=\ket{1}$.

For the state-transfer construction considered here,
we therefore use the excitation-sector spread
complexity,
\begin{equation}
C(t)=\sum_{j=1}^{N}(j-1)|f_{j1}(t)|^2,
\label{eq:excitation_complexity}
\end{equation}
the mean displacement of the excitation from site $1$.

The reference state selects the subspace in which the evolution takes
place, which is the same structure as a Krylov subspace
. The $2^N$-dimensional many-body
Hamiltonian is not tridiagonal, but its restriction to the subspace explored by
the reference state is. The requirement used in this paper is therefore only that
the Hamiltonian be tridiagonal in the physical basis on the subspace that
evolves the reference state; the single-excitation chain is our main example.
For the driven-spin family considered in
Sec.~\ref{sec:time_dependent}, the time-dependent Krylov
basis likewise coincides with the physical basis up
to phases. These phases leave the probabilities and
complexity unchanged, while their time derivatives
contribute to the effective onsite energies.

\subsection{Complexity saturation and state transfer}
\label{sec:saturation}

The Krylov picture connects to state transfer through the following
exact statement, which is the motivation for the rest of the paper.
With $P_j=|f_{j1}|^2$ and $\sum_jP_j=1$, the maximum Krylov
index $N-1$ is reached only if all probability sits at site $N$:
\begin{equation}
P_N(T)=1
\quad\Longleftrightarrow\quad
C(T)=N-1.
\label{eq:main_criterion}
\end{equation}
This holds for every chain tridiagonal on the evolving subspace
(Sec.~\ref{sec:krylov_physical}); it does not assert that every
such chain has a transfer time. When saturation occurs,
\begin{equation}
T_{\mathrm{PST}}=\min\{t>0:\,C(t)=N-1\},
\label{eq:time_from_complexity}
\end{equation}
and if the set is empty, exact PST does not occur.
Perfect endpoint transfer is therefore complete localization at the
last Krylov vector. Two consequences motivate what follows. First, any Krylov
chain whose complexity saturates has Lanczos coefficients that are couplings
realizing PST, so the couplings can be engineered on the Krylov side
(Sec.~\ref{sec:engineering}). Second, if the complexity never reaches $N-1$,
the receiver never carries the full probability and no PST is possible.

\section{Engineering the couplings from the Lanczos coefficients}
\label{sec:engineering_section}

We first show that the Lanczos coefficients of a single spin reproduce the
known engineered couplings, and that the time at which the complexity is maximal
equals the PST time. We then use the same approach on a new, time-dependent case.

\subsection{Engineered XY chain}
\label{sec:engineering}

Equation~\eqref{eq:krylov_equals_site} identifies the
Lanczos coefficients with the physical couplings. PST requires
that the evolution reaches the terminal Krylov vector,
$C(T)=N-1$ (Sec.~\ref{sec:saturation}). Hence any Krylov chain
whose complexity saturates yields, through its $b_n$ (and $a_n$),
a set of physical couplings that realize PST. The engineering
problem is thereby moved to the Krylov side: one looks for a
generator whose Krylov dynamics reaches the end of the chain.

The spin generator provides the canonical solution. For
$2J_0S_x$ the weight states form the Lanczos basis from
$\ket{S,S}$, and
\begin{equation}
b_{n+1}=J_0\sqrt{(n+1)(N-n-1)}.
\label{eq:single_spin_lanczos_coefficients}
\end{equation}
With $j=n+1$ these are precisely the couplings in
Eq.~\eqref{eq:engineered_couplings}. The Lanczos basis state
$\ket{K_n}$ is $\ket{S,m}$ with $m=S-n$, so $X_K=S-S_z$. The propagator is a
rotation by $2J_0t$ about the $x$ axis, which gives
$\langle S_z\rangle_t=S\cos(2J_0t)$. Hence
\begin{equation}
C(t)=S\left[1-\cos(2J_0t)\right]=(N-1)\sin^2(J_0t).
\label{eq:engineered_complexity_direct}
\end{equation}
The complexity first reaches its maximum $N-1$ at
$t=\pi/(2J_0)$, which is exactly the transfer time $T_{\mathrm{PST}}$ of
Eq.~\eqref{eq:engineered_time}. This is no accident. By
Eq.~\eqref{eq:main_criterion}, $C(t)=N-1$ and $P_N(t)=1$ hold at
the same times, so the first saturation time of the complexity is the PST time.
The Lanczos coefficients of the single-spin Hamiltonian therefore are the
engineered PST couplings, and the time to maximal complexity is the transfer
time.

\subsection{Time-dependent Hamiltonian engineering}
\label{sec:time_dependent}

Our aim is to extend the coupling-engineering construction to an
excitation-preserving XY chain with time-dependent interactions and
local fields,
\begin{align}
H_{\mathrm{XY}}(t)
&=\frac12\sum_{j=1}^{N-1}J_j(t)
\left(
\sigma_j^x\sigma_{j+1}^x+
\sigma_j^y\sigma_{j+1}^y
\right)
\nonumber\\
&\quad+\sum_{j=1}^{N}\epsilon_j(t)\sigma_j^+\sigma_j^-.
\label{eq:td-xy-hamiltonian}
\end{align}
The excitation number remains conserved, so an excitation initially
at site $1$ evolves within the single-excitation sector. The design
problem is to determine $J_j(t)$ and $\epsilon_j(t)$ for which this
excitation reaches site $N$ with unit probability.

We address this problem using a driven spin as an auxiliary
generator. Its time-dependent Lanczos coefficients supply the
exchange couplings and onsite energies of the physical chain.
As in the static construction, identifying these coefficients
produces candidate controls; perfect transfer additionally requires
saturation of the corresponding spread complexity. We first derive
the controls, then explain how saturation is checked numerically
with a piecewise Magnus expansion, and finally give explicit
transfer protocols.

\paragraph{Time-dependent Lanczos construction.}

Consider the spin-$S$ Hamiltonian
\begin{equation}
H_S(t)=h(t)\,\mathbf n(t)\cdot\mathbf S,
\qquad N=2S+1,
\end{equation}
where
$\mathbf n=(\sin\theta\cos\phi,\sin\theta\sin\phi,\cos\theta)$.
We define the transverse amplitude and effective detuning by
\begin{equation}
\Omega(t)=h(t)\sin\theta(t),
\qquad
\Delta(t)=h(t)\cos\theta(t)-\dot\phi(t).
\end{equation}
The physical sites are identified with the spin weight states,
\begin{equation}
\ket{j}\longleftrightarrow\ket{S,S-j+1},
\end{equation}
so that the sender and receiver correspond to the two extremal
weights.

For the time-dependent Krylov construction, we use the prescription
of Takahashi and del Campo
\cite{takahashi2025krylov}, applying Lanczos iteration to
$H_S(t)-i\partial_t$ with the fixed sender seed
$\ket{K_0(t)}=\ket{S,S}$:
\begin{align}
b_{k+1}\ket{K_{k+1}}
&=(H_S-i\partial_t)\ket{K_k}
-a_k\ket{K_k}
\nonumber\\
&\quad-b_k\ket{K_{k-1}},
\label{eq:td-lanczos}\\
a_k
&=\bra{K_k}(H_S-i\partial_t)\ket{K_k},
\nonumber
\end{align}
with $b_0=0$ and phases chosen so that the nonzero $b_k$ are
positive. The derivative acts on the moving basis vectors.
Indeed, expanding
$\ket{\psi(t)}=\sum_k\varphi_k(t)\ket{K_k(t)}$ gives
\begin{equation}
i\dot\varphi_m
=
\sum_k
\left[
\mel{K_m}{H_S}{K_k}
-i\braket{K_m}{\dot K_k}
\right]\varphi_k.
\end{equation}
Thus the matrix to be tridiagonalized includes the basis
connection, not just the instantaneous Hamiltonian.

Writing the driven spin in ladder form,
\begin{equation}
H_S
=
h\cos\theta\,S_z
+\frac{h\sin\theta}{2}
\left(e^{-i\phi}S_++e^{i\phi}S_-\right),
\end{equation}
the recursion gives
\begin{align}
\ket{K_k(t)}
&=e^{ik\phi(t)}\ket{S,S-k},
\qquad k=0,\ldots,N-1,
\label{eq:moving-krylov-basis}\\
a_k(t)
&=(S-k)h\cos\theta+k\dot\phi,
\label{eq:time-dependent-ak}\\
b_k(t)
&=\frac{\Omega(t)}{2}\sqrt{k(N-k)}.
\label{eq:time-dependent-bk}
\end{align}
Here we choose smooth controls with $\Omega(t)>0$ on the
active interval. If $\Omega$ vanishes at a pulse boundary,
the displayed basis can be specified by continuous continuation;
the normalized recursion itself has a vanishing residual
at that instant.

The phase $e^{ik\phi}$ makes the hopping coefficients real,
while
$-i\partial_t e^{ik\phi}=k\dot\phi\,e^{ik\phi}$
produces the additional diagonal term. Retaining this term
is essential and omitting it changes the effective chain.

\paragraph{Engineered XY couplings and fields.}

In the moving basis, the amplitudes obey
\begin{equation}
i\dot\varphi_k
=
b_k\varphi_{k-1}
+a_k\varphi_k
+b_{k+1}\varphi_{k+1},
\qquad
\varphi_k(0)=\delta_{k0}.
\label{eq:td-chain}
\end{equation}
This is precisely the single-excitation sector of
Eq.~\eqref{eq:td-xy-hamiltonian} when
\begin{align}
J_j(t)
&=b_j(t)
=\frac{\Omega(t)}{2}\sqrt{j(N-j)},
\nonumber\\
\epsilon_j(t)
&=a_{j-1}(t)
=Sh\cos\theta-(j-1)\Delta(t).
\label{eq:engineered-J-time}
\end{align}
The driven-spin Lanczos coefficients therefore determine the
physical exchange couplings and onsite fields in closed form.
The spatial dependence $\sqrt{j(N-j)}$ is fixed by the spin
representation, while the controls determine its temporal
envelope $\Omega(t)$ and the linear onsite gradient
$\epsilon_{j+1}(t)-\epsilon_j(t)=-\Delta(t)$.
The site-independent contribution to $\epsilon_j$ produces
a common phase within the single-excitation sector, whose
phase relative to the vacuum must still be accounted for
when transferring an encoded qubit.

Since $\varphi_k$ is the amplitude at physical site $k+1$,
\begin{equation}
C(t)=\sum_{k=0}^{N-1}k|\varphi_k(t)|^2,
\qquad
P_N(t)=|\varphi_{N-1}(t)|^2.
\end{equation}
Consequently,
\begin{equation}
C(T)=N-1
\quad\Longleftrightarrow\quad
P_N(T)=1.
\label{eq:time-dependent-criterion}
\end{equation}
Equation~\eqref{eq:engineered-J-time} supplies the candidate
couplings, while Eq.~\eqref{eq:time-dependent-criterion}
selects those driving protocols that realize endpoint PST.

\paragraph{Numerical test of complexity saturation.}

The remaining task is dynamical: evolve
Eq.~\eqref{eq:td-chain} for the chosen controls and determine
whether the complexity reaches $N-1$.
Let $\mathsf H_K(t)$ denote the tridiagonal matrix with
diagonal entries $a_k(t)$ and off-diagonal entries $b_k(t)$.
Its propagator is
\begin{equation}
U_K(T)
=
\mathcal T\exp\!\left[
-i\int_0^T\mathsf H_K(t)\,dt
\right].
\end{equation}
We evaluate this evolution using a piecewise Magnus expansion
\cite{farajiastaneh2026krylov}.

Divide the evolution interval into segments
$[t_\ell,t_{\ell+1}]$ and compose their propagators in
chronological order,
\begin{equation}
U_K(T)\simeq U_{M-1}\cdots U_0.
\end{equation}
On each segment, the Magnus expansion expresses the propagator
as the exponential of a series. Retaining the first two terms
gives
\begin{equation}
U_\ell
\simeq
\exp\!\left(
\mathcal M_{1,\ell}+\mathcal M_{2,\ell}
\right),
\label{eq:magnus-step}
\end{equation}
where
\begin{align}
\mathcal M_{1,\ell}
&=
-i\int_{t_\ell}^{t_{\ell+1}}
\mathsf H_K(t_1)\,dt_1,
\\
\mathcal M_{2,\ell}
&=
-\frac12
\int_{t_\ell}^{t_{\ell+1}}dt_1
\int_{t_\ell}^{t_1}dt_2\,
[\mathsf H_K(t_1),\mathsf H_K(t_2)].
\end{align}
The first term depends on the integrated generator,
whereas the second accounts for its noncommutativity
at different times. If
$[\mathsf H_K(t_1),\mathsf H_K(t_2)]=0$ throughout the
interval, all higher Magnus terms vanish and the first
term gives the exact propagator before numerical
quadrature error.

Starting from $\varphi_k(0)=\delta_{k0}$, the propagated
amplitudes determine the complexity and receiver probability.
Numerical saturation is assessed by refining the Magnus
step size and, where needed, comparing with independent
integration of Eq.~\eqref{eq:td-chain}.
A finite residual from maximal complexity quantifies
near-transfer; numerical convergence alone does not prove
exact saturation.

For this particular spin-generated family, the same calculation
can be performed more economically in a two-dimensional
representation. In the ordered weight basis,
\begin{equation}\label{63}
\mathsf H_K(t)
=
\Omega(t)S_x+\Delta(t)S_z+S\dot\phi(t)I.
\end{equation}
The scalar term \(S\dot{\phi}(t)I\) in Eq.~\eqref{63} contributes only a
global phase and may be omitted when computing site probabilities.
The remaining Hamiltonian, \(\Omega(t)S_x+\Delta(t)S_z\), is linear
in the spin generators. The controls \(\Omega(t)\) and \(\Delta(t)\)
determine an \(SU(2)\) rotation, while \(S\) determines how that
rotation acts on the \(N=2S+1\) chain amplitudes. To compute the
rotation, it suffices to use the spin-\(\tfrac{1}{2}\) representation,
in which the generators are \(\sigma_a/2\). The corresponding
Hamiltonian is
\begin{equation}
    H_{\mathrm{red}}(t)
    = \frac{1}{2}\bigl[\Omega(t)\sigma_x+\Delta(t)\sigma_z\bigr].
    \label{eq:reduced-spin-hamiltonian}
\end{equation}
To see why this reduction is exact, let \(u(t)\) solve
\(i\dot{u}(t)=H_{\mathrm{red}}(t)u(t)\), with \(u(0)=I_2\).
The spin-\(S\) space can be identified with the symmetric subspace
of \(n=2S=N-1\) auxiliary spins \(\tfrac{1}{2}\). On this subspace,
\(S_a=\tfrac{1}{2}\sum_{r=1}^{n}\sigma_a^{(r)}\), where the
superscript \(r\) denotes an operator acting on the \(r\)th factor.
Applying the product rule to \(U(t)=u(t)^{\otimes n}\) gives
\[
    i\dot{U}(t)
    = \left[\sum_{r=1}^{n}H_{\mathrm{red}}^{(r)}(t)\right]U(t).
\]
Since \(U(t)\) applies the same rotation to every factor, it
preserves the symmetric subspace. On that subspace, the generator
in brackets is precisely \(\Omega(t)S_x+\Delta(t)S_z\).
Thus the restriction of \(U(t)\) gives the full spin-\(S\)
propagator up to the omitted global phase, even for time-dependent
controls. Equation~\eqref{eq:reduced-spin-hamiltonian} therefore
computes the common rotation without truncating the chain to two
sites.

Write
\[
    u(t)|0\rangle
    = \alpha(t)|0\rangle+\beta(t)|1\rangle,
    \qquad
    p(t)=|\beta(t)|^2=1-|\alpha(t)|^2,
\]
where \(\alpha(t)=u_{11}(t)\) and \(\beta(t)=u_{21}(t)\).
The initial highest-weight state corresponds to
\(|0\rangle^{\otimes n}\), while the chain basis state with
index \(k\) corresponds to the normalized symmetric state with
\(k\) spins down. In the evolved product state, each of the
\(\binom{n}{k}\) configurations with \(k\) spins down has the same
amplitude \(\alpha(t)^{n-k}\beta(t)^k\). The overlap with their
normalized symmetric combination is therefore
\(\sqrt{\binom{n}{k}}\,\alpha(t)^{n-k}\beta(t)^k\).
Taking its squared modulus gives the binomial distribution, therefore
\begin{align}
|\varphi_k(t)|^2
&=\binom{N-1}{k}p(t)^k[1-p(t)]^{N-1-k},
\nonumber\\
C(t)&=(N-1)p(t),
\label{eq:time-binomial}\\
P_N(t)&=p(t)^{N-1},
\qquad
V(t)=(N-1)p(t)[1-p(t)].
\nonumber
\end{align}
These are exactly the probabilities of the engineered chain:
the omitted scalar and the moving-basis phases do not affect
them. The reduced representation is therefore a computational
simplification of the same saturation test, not a different
coupling-engineering prescription.

In particular,
\begin{equation}
C(T)=N-1
\quad\Longleftrightarrow\quad
\alpha(T)=0.
\label{eq:alpha-zero-pst}
\end{equation}
Although this exact condition is independent of $N$, numerical
accuracy requirements are not. A residual
$r=|\alpha(T)|$ gives
\begin{equation}
P_N(T)=(1-r^2)^{N-1}.
\end{equation}
Thus numerical near-saturation must be assessed at the intended
chain length. Neither Magnus propagation nor direct numerical
integration alone proves that a residual is exactly zero.
\begin{figure}[h]
\IfFileExists{fig_alpha_map.pdf}
{\includegraphics[width=\columnwidth]{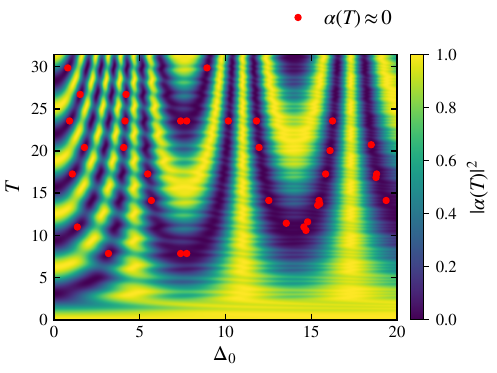}}
{\fbox{\parbox{0.9\columnwidth}{\centering
[fig\_alpha\_map.pdf]}}}
\caption{
Transfer diagnostic for the Lanczos-engineered XY chain
with constant interaction envelope $\Omega$ and modulated
onsite gradient $\Delta(t)=\Delta_0\cos\nu t$, with
$\Omega=1$ and $\nu/\Omega=2$.
The color shows the normalized complexity deficit
$|\alpha(T)|^2=1-C(T)/(N-1)$, calculated using piecewise
Magnus propagation in the exact spin-$\tfrac12$
representation. Red points mark numerical near-transfer
candidates refined by independent integration.
For an $N$-site chain, the receiver probability is
$P_N(T)=[1-|\alpha(T)|^2]^{N-1}$.
Small residuals indicate approximate transfer rather
than an analytic proof of exact PST.}
\label{fig:magnus}
\end{figure}
\paragraph{Transfer protocols.}

The construction can now be applied to specific choices of
the temporal controls.

(i)~\emph{Constant-control benchmark.}
For constant $\Omega>0$ and $\Delta$, let
$\Omega_R=\sqrt{\Omega^2+\Delta^2}$. The complexity is
\begin{equation}
C(t)
=
(N-1)\frac{\Omega^2}{\Omega_R^2}
\sin^2\!\frac{\Omega_Rt}{2}.
\end{equation}
It saturates if and only if $\Delta=0$, first at
$T=\pi/\Omega$.
In the original spin controls this is the resonance condition
$\dot\phi=h\cos\theta$
\cite{rabi1937space,farajiastaneh2026krylov}.
Up to a site-independent energy, the physical chain then
reduces to the static engineered chain with $J_0=\Omega/2$.
For constant $h,\theta,\dot\phi$, the moving basis may depend
on time, but the Lanczos coefficients are constant.
A nonzero constant detuning prevents saturation.

(ii)~\emph{Explicit time-dependent coupling design.}
Set $\Delta(t)\equiv0$ and choose a smooth pulse
$\Omega(t)$ whose area satisfies
\begin{equation}
\int_0^T\Omega(t)\,dt=\pi
\quad \pmod{2\pi}.
\label{eq:td-pulse-area}
\end{equation}
The effective generators commute at different times, giving
\begin{equation}
C(t)
=
(N-1)\sin^2\!\left[
\frac12\int_0^t\Omega(s)\,ds
\right].
\end{equation}
The pulse-area condition therefore guarantees exact saturation.
A particularly simple physical implementation is
\begin{equation}
J_j(t)=\frac{\Omega(t)}{2}\sqrt{j(N-j)},
\qquad
\epsilon_j(t)=0,
\label{eq:td-resonant-design}
\end{equation}
obtained from the auxiliary controls
$h=\Omega$, $\theta=\pi/2$, and constant $\phi$.
This explicitly engineers a time-dependent XY chain with PST:
the pulse shape may be chosen freely, subject to the area
condition and the stated regularity and sign convention.
Magnus terminates at first order for this effective commuting
generator; numerical quadrature of the pulse area may still
introduce integration error.

(iii)~\emph{Noncommuting controls.}
For constant $\Omega$ and a modulated gradient
$\Delta(t)=\Delta_0\cos\nu t$, the effective generators
generally do not commute.
Figure~\ref{fig:magnus} shows the normalized complexity
deficit as a function of the gradient amplitude and
evolution time for $\nu/\Omega=2$.
The low-deficit regions identify promising temporal
controls within the Lanczos-engineered family, while
the red points mark numerical near-transfer candidates
refined by independent integration.
An equivalent diagnostic is
\begin{equation}
|\alpha(T)|^2
=
1-\frac{C(T)}{N-1}.
\end{equation}Any exact zero of $|\alpha(T)|$ supplies a PST protocol through
Eq.~\eqref{eq:engineered-J-time}; a numerically small value
instead quantifies approximate transfer through
$P_N(T)=[1-|\alpha(T)|^2]^{N-1}$.

The driven spin thus serves a concrete engineering purpose:
its Lanczos coefficients determine a family of physical
time-dependent XY couplings and fields, and its complexity
determines whether those controls transfer the excitation.
The resonant pulse family gives explicit exact designs,
while Magnus propagation supplies a numerical saturation
test for more general, noncommuting protocols.
\section{Operator Krylov engineering for an uninitialized medium}
\label{sec:operator_pst}

Di Franco \textit{et al.} demonstrated that perfect
qubit transfer can be achieved without initializing
the intermediate spins
\cite{difranco2008perfect}.
Their Ising-chain protocol uses a measurement of
$\sigma_N^z$ before the evolution, a measurement of
$\sigma_1^z$ afterward, and a conditional receiver
correction. Here the relevant Krylov description
concerns operator rather than state evolution:
we follow the Heisenberg orbit of an endpoint
operator within a closed operator subspace.
The resulting dynamics supplies the endpoint
relations which, combined with the measurements
and correction of
Ref.~\cite{difranco2008perfect},
establish perfect qubit transfer.
\subsection{Reduction to an invariant operator chain}
Consider the transverse-field Ising Hamiltonian
\begin{equation}
H_{\mathrm I}
=
\sum_{j=1}^{N-1}J_j\sigma_j^z\sigma_{j+1}^z
+
\sum_{j=1}^{N}B_j\sigma_j^x,
\label{eq:op_ising_hamiltonian}
\end{equation}
used in Ref.~\cite{difranco2008perfect},
initially leaving its positive interactions and
fields unspecified. Unlike the XY example,
the single-excitation sector is not invariant
under this Hamiltonian. Instead, the relevant
reduction occurs in operator space.

Using a Jordan--Wigner transformation, with the string axis
chosen along $x$, introduce the Majorana operators
\begin{align}
\gamma_{2j-1}
&=
\left(\prod_{k<j}\sigma_k^x\right)\sigma_j^z,
\nonumber\\
\gamma_{2j}
&=
\left(\prod_{k<j}\sigma_k^x\right)\sigma_j^y,
\qquad j=1,\ldots,N.
\label{eq:op_majoranas}
\end{align}
They satisfy
$\{\gamma_a,\gamma_b\}=2\delta_{ab}I$
and are orthonormal under the normalized
Hilbert--Schmidt inner product. Since
\begin{equation}
\sigma_j^x=i\gamma_{2j-1}\gamma_{2j},
\qquad
\sigma_j^z\sigma_{j+1}^z
=i\gamma_{2j}\gamma_{2j+1},
\end{equation}
the Hamiltonian becomes
\begin{equation}
H_{\mathrm I}
=
i\sum_{\ell=1}^{2N-1}
g_\ell\gamma_\ell\gamma_{\ell+1},
\qquad
g_{2j-1}=B_j,\quad g_{2j}=J_j.
\label{eq:op_majorana_hamiltonian}
\end{equation}
Its commutator closes on the Majoranas:
\begin{equation}
\mathcal L\gamma_\ell
=
2ig_{\ell-1}\gamma_{\ell-1}
-
2ig_\ell\gamma_{\ell+1},
\label{eq:op_majorana_commutator}
\end{equation}
where absent boundary terms vanish.

For the reference operator
$O_0=\sigma_1^z=\gamma_1$,
nonzero $g_\ell$ therefore imply
\begin{equation}
\mathcal K_{\mathrm{op}}(\mathcal L,\sigma_1^z)
=
\operatorname{span}_{\mathbb C}
\{\gamma_1,\ldots,\gamma_{2N}\}.
\label{eq:op_invariant_space}
\end{equation}
Thus the Heisenberg orbit of $\sigma_1^z$
occupies a $2N$-dimensional invariant subspace
of the full $4^N$-dimensional operator space.
This parallels the restriction of the XY
dynamics to the single-excitation sector,
but does not restrict the many-body state
to a small Hilbert subspace.

With the phase convention
\begin{equation}\label{eq:op_majorana_krylov_basis}
|K_n)=(-i)^n|\gamma_{n+1}),
\qquad n=0,\ldots,2N-1,
\end{equation}
Eq.~\eqref{eq:op_majorana_commutator} is already
in Lanczos form, with
\begin{equation}
a_n^{\mathrm{op}}=0,
\qquad
b_\ell^{\mathrm{op}}=2g_\ell,
\quad \ell=1,\ldots,2N-1.
\end{equation}
The physical controls are consequently
alternating operator Lanczos links:
\begin{equation}
B_j=\frac{b_{2j-1}^{\mathrm{op}}}{2},
\qquad
J_j=\frac{b_{2j}^{\mathrm{op}}}{2}.
\label{eq:op_control_identification}
\end{equation}

\subsection{Engineering a saturating operator chain}

As in Sec.~\ref{sec:engineering}, we construct
a transfer profile by choosing a fictitious-spin
generator whose complexity reaches the terminal
index. Here the required dimension is $M=2N$,
so take
\begin{equation}
G=\lambda S_x,
\qquad
S=\frac{2N-1}{2},
\qquad \lambda>0,
\end{equation}
with the highest-weight reference vector.
Its Lanczos coefficients are
\begin{equation}
b_\ell^{\mathrm{op}}
=
\frac{\lambda}{2}\sqrt{\ell(2N-\ell)}.
\label{eq:op_spin_coefficients}
\end{equation}
The spin-rotation calculation used previously
gives
\begin{equation}
C_{\mathrm{op}}(t)
=
(2N-1)\sin^2\!\left(\frac{\lambda t}{2}\right),
\label{eq:op_spin_complexity}
\end{equation}
whose first saturation occurs at $T=\pi/\lambda$.
The opposite signs of state and Heisenberg
evolution do not affect this complexity.

Identifying these coefficients with the physical
links in Eq.~\eqref{eq:op_control_identification}
yields
\begin{align}
B_j
&=
\frac{\lambda}{4}
\sqrt{(2j-1)(2N-2j+1)},
\nonumber\\
J_j
&=
\frac{\lambda}{4}
\sqrt{4j(N-j)}.
\label{eq:op_engineered_controls}
\end{align}
In the operator Lanczos basis, the restricted
Liouvillian is then represented by
$\mathsf L_K=\lambda S_x$.
Writing $\lambda=4J$, we recover precisely
the fields and interactions of
Ref.~\cite{difranco2008perfect},
with first saturation time
\begin{equation}
T=\frac{\pi}{4J}.
\end{equation}

The construction is directly analogous to the
XY example: the Lanczos coefficients of a
saturating spin generator determine physical
controls. In the XY case they are
excitation-hopping couplings, whereas here
they alternate between transverse fields
and Ising interactions, with the factor
of $1/2$ in
Eq.~\eqref{eq:op_control_identification}.
This supplies a sufficient engineered profile,
not a uniqueness result for
complexity-saturating chains.

\subsection{From operator localization to qubit transfer}

The distinction between state and operator
localization is essential. To establish the
transfer protocol, we require the full operator
evolution, including its phases, rather than
only the scalar complexity.

At $T=\pi/\lambda$, the restricted propagator is
$e^{i\pi S_x}$. In the ordered spin-weight basis,
\begin{equation}
e^{i\pi S_x}|S,m\rangle
=
i^{2S}|S,-m\rangle.
\end{equation}
Converting back through
Eq.~\eqref{eq:op_majorana_krylov_basis}
therefore gives
\begin{equation}
\gamma_a(T)
=
(-1)^{a-1}\gamma_{2N+1-a},
\qquad a=1,\ldots,2N.
\label{eq:op_majorana_reflection}
\end{equation}
In particular,
\begin{equation}
\sigma_1^z(T)=\gamma_{2N}
=
\left(\prod_{k<N}\sigma_k^x\right)\sigma_N^y,
\end{equation}
which is a nonlocal string rather than a local
receiver observable.

Nevertheless, the signed reflection provides
the endpoint identities required for decoding.
Introduce the conserved parity
\begin{equation}
P=\prod_{j=1}^{N}\sigma_j^x,
\qquad [P,H_{\mathrm I}]=0.
\end{equation}
The receiver Pauli operators satisfy
\begin{align}
\sigma_N^x&=i\gamma_{2N-1}\gamma_{2N},
\nonumber\\
\sigma_N^y&=iP\gamma_{2N-1},
\nonumber\\
\sigma_N^z&=-iP\gamma_{2N}.
\end{align}
Using Eq.~\eqref{eq:op_majorana_reflection}
and the multiplicativity of Heisenberg
evolution gives
\begin{align}
\sigma_N^x(T)&=\sigma_1^x,
\nonumber\\
\sigma_1^z(T)\sigma_N^y(T)
&=\sigma_1^y\sigma_N^z,
\nonumber\\
\sigma_1^z(T)\sigma_N^z(T)
&=\sigma_1^z\sigma_N^z.
\label{eq:op_endpoint_relations}
\end{align}
These reproduce the relations underlying the
protocol of
Ref.~\cite{difranco2008perfect}.

Specifically, let $\rho_{\mathrm{in}}$ denote the
initial density matrix of the input qubit at site $1$,
which is assumed to be uncorrelated with the remainder
of the chain. Measure $\sigma_N^z$ before evolution,
obtaining $b=\pm1$, and measure $\sigma_1^z$ after
evolution for time $T$, obtaining $a=\pm1$.
Conditioned on outcomes $(a,b)$ of nonzero probability,
the receiver state is
\begin{equation}
\rho_N^{(a,b)}
=
\begin{cases}
\rho_{\mathrm{in}},&ab=+1,\\
\sigma^x\rho_{\mathrm{in}}\sigma^x,&ab=-1,
\end{cases}
\end{equation}
where the input and receiver single-qubit bases
are identified. This result is independent of the
initial state of the intermediate spins
\cite{difranco2008perfect}.
A local $\sigma_N^x$ correction for opposite
outcomes completes the transfer.
The complexity perspective thus separates
engineering from decoding. A saturating
auxiliary operator chain supplies candidate
physical controls through its Lanczos
coefficients. Establishing qubit transfer
additionally requires the appropriate endpoint
relations. For the present Ising model,
the exact fictitious-spin evolution supplies
these relations; maximal complexity of a
single operator would not, by itself,
establish transfer for a general model.

\section{Conclusion and Outlook}
\label{sec:conclusion}

We have developed a Krylov-space perspective on quantum
state transfer that connects subspace reduction,
localization, and coupling engineering. The construction
starts from a physical Hamiltonian with unspecified
couplings and a reference state or operator that selects
the dynamically accessible subspace. When the generator
restricted to this subspace has a chain representation
aligned with the relevant physical states or operators,
its matrix elements can be identified with Lanczos
coefficients. One can then choose an auxiliary generator
whose Krylov evolution reaches the terminal basis vector
and match its Lanczos coefficients to the physical
couplings and onsite terms. In this way, complexity
saturation supplies the localization condition, while
coefficient matching translates the auxiliary dynamics
into a physical transfer protocol.

For an excitation-preserving XY chain seeded at an
endpoint, the state Krylov basis coincides with the
single-excitation site basis. Spread complexity is
therefore the mean displacement of the excitation,
and its maximal value is attained if and only if
the excitation is perfectly localized at the receiver.
The Lanczos coefficients of a fictitious spin recover
the established square-root coupling profile, with
the first complexity-saturation time equal to the
perfect-transfer time. This example illustrates how
a solvable auxiliary localization problem determines
both the interactions and the transfer dynamics of
a physical chain.

The driven-spin construction extends this prescription
to time-dependent couplings and fields, yielding exact
resonant pulse protocols and numerical diagnostics for
more general controls. The operator-space construction
similarly recovers the engineered Ising interactions
and transverse fields for measurement-assisted transfer
through an uninitialized medium. In this setting,
operator localization must be supplemented by the
endpoint identities required for decoding. Maximal
complexity of a single operator is not, by itself,
a general certificate of qubit transfer.

The localization viewpoint also accommodates interior
receivers, for which maximal complexity is no longer
the appropriate condition. If the receiver corresponds
to the Krylov vector $\ket{K_r}$, perfect localization
is equivalent to $C(T)=r$ and $V(T)=0$.
Thus endpoint saturation is a special case of a broader
moment-based criterion for localization at a prescribed
Krylov vector. Whenever that vector represents a
physical receiver, the criterion certifies transfer
to the corresponding site.

The scope of the framework depends on the compatibility
of the Krylov representation with realizable physical
controls and on localization under the chosen auxiliary
dynamics. Extending this correspondence beyond the
settings considered here suggests two promising
directions. Open-system generalizations of Krylov
complexity
\cite{bhattacharyya2026krylov,
baggioli2026quantum,
bhattacharya2022operator}
may help adapt the construction to decoherence and
loss, provided that normalized localization is
distinguished from transfer probability and fidelity.
Higher-dimensional lattices and graphs offer another
direction. A single-reference Lanczos chain may suffice
when its basis retains the required physical
interpretation, while block-Lanczos or multiple-reference
constructions may describe more general transfer
channels. These extensions motivate a broader search
for auxiliary generators with controllable localization
dynamics whose Krylov coefficients can be implemented
as physical transfer controls.

\section{ACKNOWLEDGMENTS}

We thank A. Tangestani for helpful discussions.
This work was supported by the Tarh-e-Sobat grant (No. 11/157663).
ChatGPT (OpenAI) was used as an AI-assisted tool during the preparation of this manuscript. 

\bibliographystyle{unsrtnat}
\bibliography{refs}

\end{document}